\newcommand{\sym}[3]{ 
    \num[round-mode=places, round-precision={#3}]{#1}
    \pm
    \num[round-mode=places, round-precision={#3}]{#2}
}
\newcommand{\asym}[4]{ 
    \num[round-mode=places, round-precision={#4}]{#1}
    ^{+\num[round-mode=places, round-precision={#4}]{#2}}
    _{-\num[round-mode=places, round-precision={#4}]{#3}}
}
\newcommand{\round}[2]{ 
    \num[round-mode=places, round-precision={#2}]{#1}
}

\def\name{BGEM J1853--1854}
\def\longname{BGEM J185327.66--185425.59}
\def\periodblackgem{\asym{540.0576895027208}{0.17485746230065047}{0.08743428597178138}{2}}

\def\ra{18:53:27.66}
\def\dec{-18:54:25.59}

\def\sourceid{4086171691478414848}
\def\parallax{\sym{0.30701397275227144}{0.16894512}{2}}
\def\tentativeparallaxbias{\round{-0.03623676814263217}{3}}
\def\pmra{\sym{3.465586903049659}{0.09517414}{2}}
\def\pmdec{\sym{-3.942878765428239}{0.07193829}{2}}
\def\gaiaG{\sym{18.797710}{0.002682}{3}}
\def\gaiaBP{\sym{18.770823}{0.014651}{3}}
\def\gaiaRP{\sym{18.943119}{0.028810}{3}}

\def\ebprp{\round{-0.0459}{4}}

\def\velocitysemiamp{\sym{97.661535}{5.906619}{0}}
\def\systemicvelocity{\sym{40.319690}{4.217035}{0}}

\def\heRound{1}
\def\heliumlines{
    $\round{4025.60}{\heRound}$,
    $\round{4100.04}{\heRound}$,
    $\round{4199.83}{\heRound}$,
    $\round{4338.67}{\heRound}$,
    $\round{4541.59}{\heRound}$,
    $\round{4685.70}{\heRound}$,
    $\round{4859.32}{\heRound}$,
    $\round{5411.52}{\heRound}$,
    $\round{6560.10}{\heRound}$, and
    $\round{6683.20}{\heRound}$
    {\rm \AA}
    }

\def\kms{\rm km~s^{-1}}
\def\mas{\rm mas}

\def\s{\rm s}

\documentclass[twocolumn]{aastex701}

\usepackage{siunitx} 
\usepackage{amsmath}
\usepackage{graphicx}

\begin{document}

\title{Discovery of a hot, 9-minute orbital period, ultra-compact accreting binary: \name}

\shorttitle{The ultra-compact binary \name}
\shortauthors{Kosakowski, Pelisoli, Van Roestel et al.}

\author[orcid=0000-0002-9878-1647]{Alekzander Kosakowski}
\affiliation{Department of Physics and Astronomy, University of North Carolina at Chapel Hill, Chapel Hill, NC 27599, USA}
\email{alekzander.kosakowski@unc.edu}  

\author[orcid=0000-0003-4615-6556]{Ingrid Pelisoli}
\affiliation{Department of Physics, University of Warwick, Gibbet Hill Road, Coventry, CV4 7AL, UK}
\email{ingrid.pelisoli@warwick.ac.uk}

\author[0000-0002-2626-2872]{J. van Roestel}
\affiliation{Institute of Science and Technology Austria, Am Campus 1, 3400 Klosterneuburg, Austria}
\affiliation{Anton Pannekoek Institute for Astronomy, University of Amsterdam, 1090 GE Amsterdam, The Netherlands}
\email{jcjvanroestel.astro@gmail.com}

\author[0009-0008-1174-8280]{Felix Arnon Teutloff}
\affiliation{Hamburger Sternwarte, University of Hamburg, Gojenbergsweg 112, 21029 Hamburg, Germany}
\email{felix.teutloff@uni-hamburg.de}

\author[orcid=0000-0002-6540-1484]{Thomas Kupfer} 
\affiliation{Hamburger Sternwarte, University of Hamburg, Gojenbergsweg 112, 21029 Hamburg, Germany}
\affiliation{Department of Physics and Astronomy, Texas Tech University, 2500 Broadway, Lubbock, TX 79409, USA}
\email{thomas.kupfer@uni-hamburg.de}

\author[orcid=0009-0004-5995-9811]{William Weitian Yu}
\affiliation{Hamburger Sternwarte, University of Hamburg, Gojenbergsweg 112, 21029 Hamburg, Germany}
\email{wyuastro@gmail.com}

\author{Gavin Ramsay}
\affiliation{Armagh Observatory and Planetarium, College Hill, Armagh, BT61 9DG, UK}
\email{gavin.ramsay@armagh.ac.uk}

\author{Paul J. Groot}
\affiliation{Department of Astrophysics/IMAPP, Radboud University, P.O. Box 9010, 6500 GL, Nijmegen, The Netherlands}
\email{p.groot@astro.ru.nl}
\affiliation{Department of Astronomy and Institute for Data Intensive Astronomy, Department of Astronomy, University of Cape Town, Rondebosch, South Africa}
\affiliation{South African Astronomical Observatory, P.O. Box 9, 7935 Observatory, South Africa}

\author{Sumari Barocci-Faul}
\affiliation{Hamburger Sternwarte, University of Hamburg, Gojenbergsweg 112, 21029 Hamburg, Germany}
\email{sumari.barocci-faul@uni-hamburg.de}

\author{Steven D. Bloemen}
\affiliation{Department of Astrophysics/IMAPP, Radboud University, P.O. Box 9010, 6500 GL, Nijmegen, The Netherlands}
\email{s.bloemen@astro.ru.nl}

\author{V.~S. Dhillon}
\affiliation{Astrophysics Research Cluster, School of Mathematical and Physical Sciences, University of Sheffield, Sheffield, S3 7RH, United Kingdom}
\affiliation{Instituto de Astrof\'{i}sica de Canarias, E-38205 La Laguna, Tenerife, Spain}
\email{vik.dhillon@sheffield.ac.uk}

\author[orcid=0000-0001-7230-7034]{Victor Moloi}
\affiliation{Department of Astronomy, University of Cape Town, Private Bag X3, Rondebosch, 7701, South Africa}
\affiliation{South African Astronomical Observatory, P.O. Box 9, 7935 Observatory, South Africa}
\email{victor@saao.ac.za}

\author{Danielle L. A. Pieterse}
\affiliation{Department of Astrophysics/IMAPP, Radboud University, P.O. Box 9010, 6500 GL, Nijmegen, The Netherlands}
\email{d.pieterse@astro.ru.nl}

\author[orcid=0000-0001-5387-7189]{Simone Scaringi}
\affiliation{Centre for Extragalactic Astronomy, Department of Physics, Durham University, South Road, Durham, DH1 3LE, UK}
\affiliation{INAF -- Osservatorio Astronomico di Capodimonte, Salita Moiariello 16, I-80131 Napoli, Italy}
\email{simone.scaringi@durham.ac.uk}

\author{Hugo Tranin}
\affiliation{Departament de F{\'\i}sica Qu{\`a}ntica i Astrof{\'i}sica (FQA), Universitat de Barcelona (UB), c. Mart{\'i} i Franqu{\`e}s, 1, 08028 Barcelona, Spain}
\affiliation{Institut de Ci{\`e}ncies del Cosmos (ICCUB), Universitat de Barcelona (UB), c. Mart{\'i} i Franqu{\`e}s, 1, 08028 Barcelona, Spain}
\email{htranin@icc.ub.edu}

\author{Paul Vreeswijk}
\affiliation{Department of Astrophysics/IMAPP, Radboud University, P.O. Box 9010, 6500 GL, Nijmegen, The Netherlands}
\email{p.vreeswijk@astro.ru.nl}

\collaboration{all}{The BlackGEM collaboration}

\begin{abstract}
We present the discovery and optical follow-up analysis of a new 9-minute ultra-compact accreting binary, \name, identified in the BlackGEM Fast Synoptic Survey. Follow-up multi-band time series photometry with the NTT+ULTRACAM combination confirms periodic photometric variability with a period of 540 seconds. Optical spectroscopy reveals strong He {\sc ii} emission lines. No hydrogen or neutral helium lines are detected.  Time-series spectroscopy using the SOAR+Goodman combination reveals double-peaked emission features that move in-sync with a period of 540 seconds. Doppler maps of the strongest He {\sc ii} emission features further demonstrate the presence of a (hot) accretion disc. Archival photometry from ATLAS, PanSTARRS1, and Gaia DR4, combined with our BlackGEM and ULTRACAM data, provide constraints on the changing orbital period over a 14-year baseline and uncover a measurable orbital period change at $\dot{P}= (-1.57 \pm 0.16) \times 10^{-12}~{\rm s~s^{-1}}$. \name\ is a new verification binary for the upcoming \textit{LISA} gravitational wave space mission with an expected ${\rm SNR}\approx8$ and ${\rm SNR}\approx30$ after 3 and 48 months of \textit{LISA} observations, respectively. The presence of only He {\sc ii} emission indicates the source most likely only very recently started mass-transfer at a relatively high rate. As such it links the growing sample of very short period (semi-)detached double white dwarf binaries, to the longer-period (P$_{\rm orb}>$10 min) AM CVn system that have stabilised their mass-transfer. 
\end{abstract}


\section{Introduction} 
\begin{figure*}
    \centering
    \includegraphics[width=1.0\linewidth]{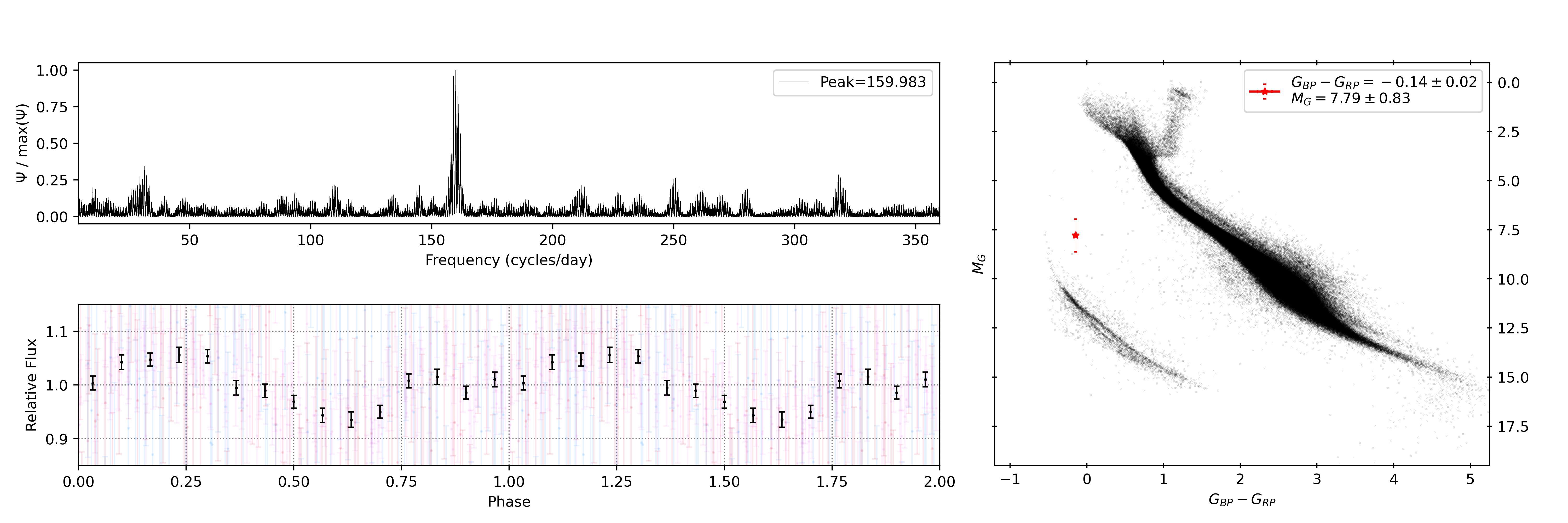}
    \caption{Upper left: Normalized $\Psi$-statistic power spectrum for the BlackGEM data of \name. Lower left: Phase-folded multi-band BlackGEM light curve of \name\ (colored points) with the flux-weighted phase-binned measurements over-plotted (black). Right: Gaia DR3 color-magnitude diagram marking the location of \name\ with a red marker.}
    \label{fig:periodgram}
\end{figure*}

Ultra-compact binaries consist of two evolved objects / stellar remnants orbiting a common center of mass with orbital period shorter than $\sim60~{\rm min}$ \citep{Green2025}. To reach these short orbital periods, the binary must have survived two stages of mass transfer, including at least one episode of common envelope evolution \citep[e.g.][]{Nelemans2001, NelemansTout2005}. Two outstanding questions in binary evolution are the nature of these episodes of mass transfer, which are essential to the formation and evolution of the population of compact binaries, as well as the link of these ultra-compact binaries to exploding white dwarfs as seen in thermonuclear transients (supernovae Type Ia(x) and related classes).

Ultra-compact binaries which contain a white dwarf accreting material from a helium-rich companion are classified as AM\,CVn-type binaries. Those with orbital period in the range $\approx20-60~{\rm min}$ can show outbursts with amplitudes $\sim2-5~{\rm mag}$ as a result of disc instabilities (e.g. \citealt{Levitan2015, TACOS21, Ramsay26}). At longer or shorter orbital periods, the accretion disc is always on the stable cool or hot branches of the disk-instability model and typically does not show outbursts \citep[see][ for a review of the disk-instability for dwarf novae in accreting binaries]{Hameury2020}.

AM CVn binaries are predicted to be persistent gravitational wave sources in the \textit{LISA} pass-band \citep[e.g.][]{LISA_LLR, KupferLISA24}. The sources with the highest signal-to-noise ratio are referred to as `verification binaries' and are expected to be individually resolved by \textit{LISA}, while the Galactic population of compact binaries forms a foreground `fog' against which events such as mergers with supermassive black holes are detected. The shape and strength of this foreground is crucial input information for gravitational wave detectors \citep{Nelemans2004, LISA_LLR}.

More than 100 AM CVn-type ultra-compact binaries have been identified so far \citep{Green2025}, with a growing number being discovered in archival data from all-sky photometric time domain surveys such as the RApid Temporal Survey \citep[RATS;][]{RamsayHakala2005}, OmegaWhite \citep{Macfarlane2015}, the Asteroid Terrestrial-impact Last Alert System \citep[ATLAS;][]{tonry2018, heinze2018}, and the ZTF Galactic Plane survey \citep{kupferztf21}. However, a large fraction of the expected Galactic population is still unknown and large gaps in our understanding of binary evolution persists. This is particularly true for the systems at the shortest orbital periods, where the interplay between gravitational wave emission, mass transfer, tides, and remaining entropy create a complex set of parameters to trace the general evolution of these systems. As a consequence, it is currently unclear which initially detached systems will merge, possibly explode as a thermonuclear supernova, or survive as a stable mass-transferring binary.

Here we present the discovery and optical follow-up analysis of \longname\ (hereafter \name), a new ultra-compact AM CVn-type accreting binary which shows evidence for a hot accretion disc and consistent periodic photometric and spectroscopic variability at period $P=540~{\rm s}$.

\begin{figure*}
    \centering
    \includegraphics[width=1.0\linewidth]{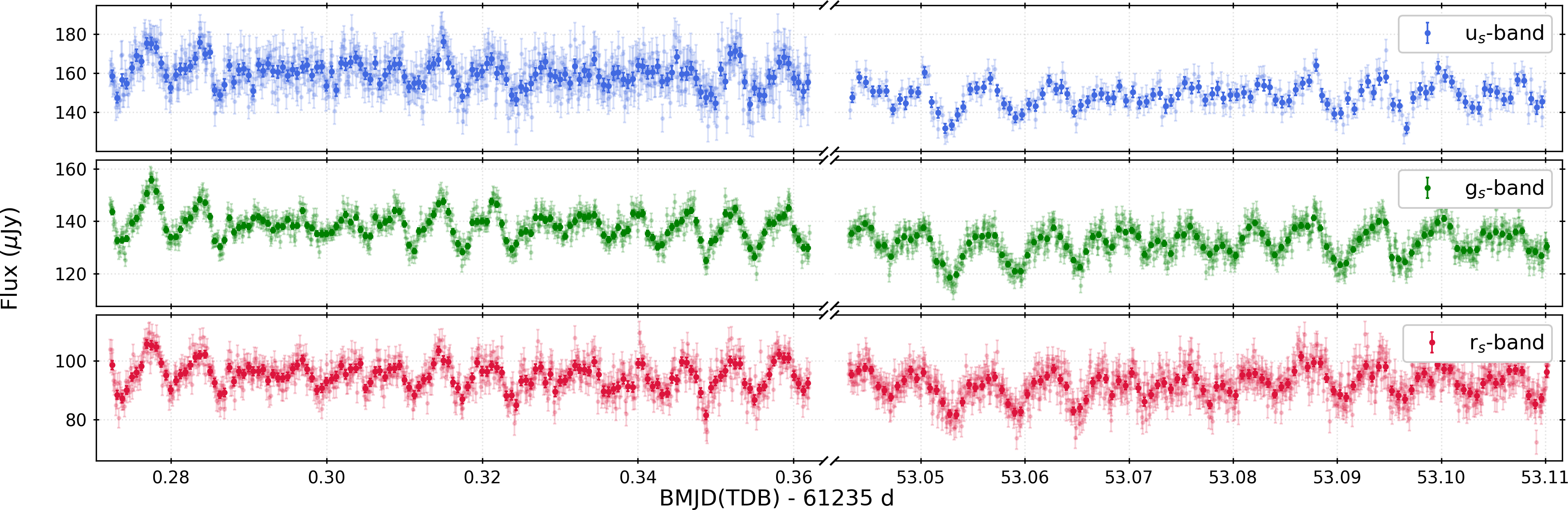}
    \caption{ULTRACAM u-, g-, and r-band light curves of \name\ as observed on 2026 July 13 and 2026 September 04. A multi-frequency pattern can be seen in all three data sets on both nights.}
    \label{fig:ultracam_full_lc}
\end{figure*}
\begin{figure}
    \centering
    \includegraphics[width=1.0\linewidth]{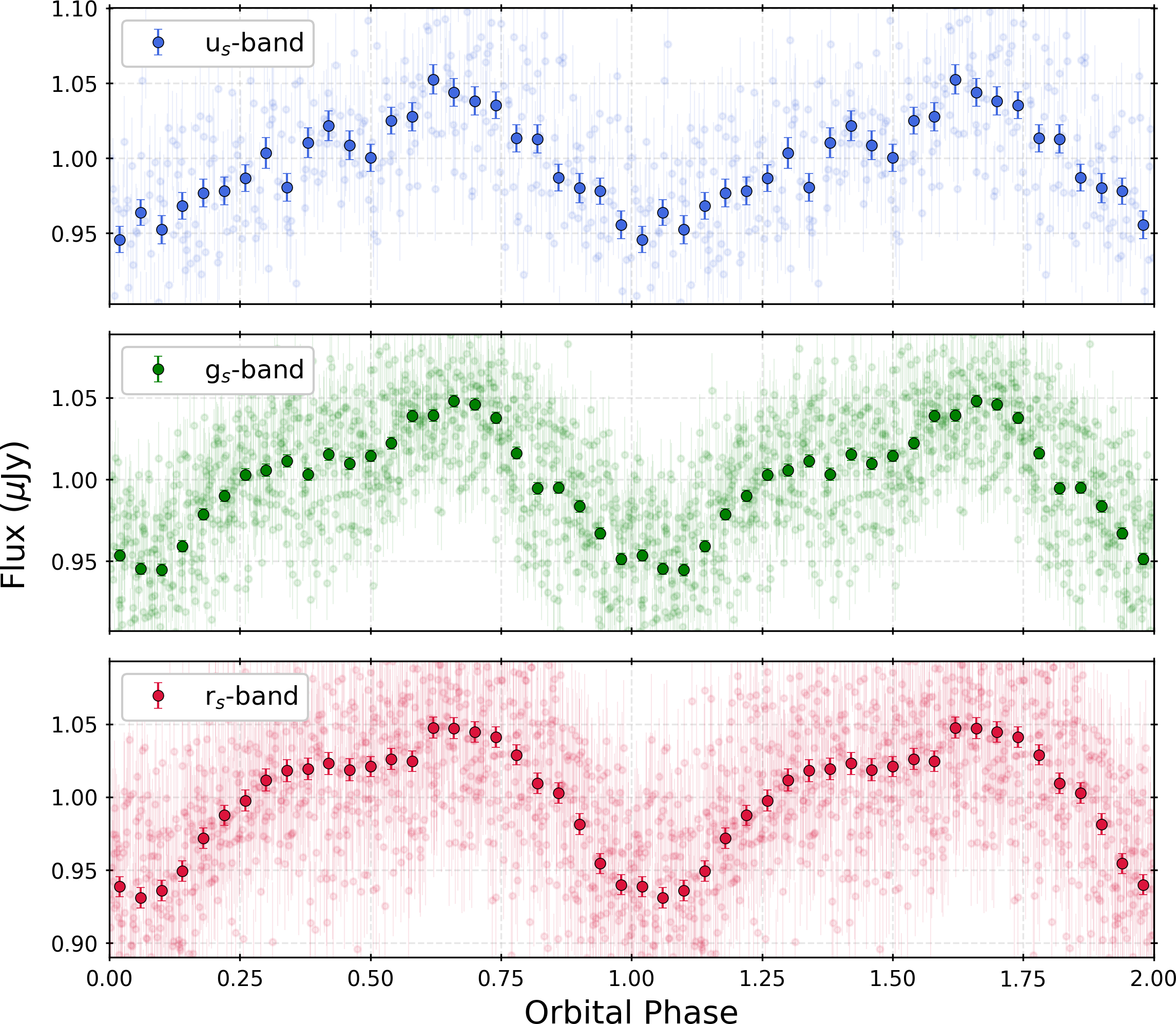}
    \caption{Phase-binned ULTRACAM light curves of \name\ as observed on 2026 September 04.}
    \label{fig:ultracam_lc}
\end{figure}


\section{Target Identification}\label{sec:target_id}

\name\ was identified with BlackGEM, which operates three 65 cm robotic telescopes at the European Southern Observatory, La Silla, Chile \citep{groot2024}. Next to its prime science goal to identify the optical counterparts of gravitational wave events, it conducts several surveys, including a `Fast Synoptic Survey' (FSS), which performs `deep drilling' observations of individual fields along the Galactic Plane and Bulge in the $uqi$ filters. It therefore probes short timescale stellar variability of minutes to hours (van Roestel et al. in prep).

\name\ was observed on two consecutive nights with 5.0 hour exposure sequences on 2025 June 1 \& 2 as part of the BG FSS. These observations spanned airmass 1.02--1.25 with good weather on the first night, and only 3.5 hours of useful data on the second night. The observations used the typical $uqi$ filter sequence. The typical signal-to-noise ratio (SNR) of the observations was 20, 5, and 6 in the $q$, $u$, and $i$ filters. The light curves of all sources in the field were searched for periodic variability using the $\Psi$-statistic periodogram \citep{saha&vivas2017, Princy2023}. \name\ was 
identified as a variable with a period of $P=\periodblackgem~{\rm s}$. The resulting periodogram and phase-binned BlackGEM light curve of \name\ are presented in Figure \ref{fig:periodgram}.

\section{Photometric Observations}\label{sec:photometry}
\subsection{ULTRACAM photometry}

\name\ was observed with ULTRACAM \citep{dhillon2007}, mounted on the $3.5$\,m ESO New Technology Telescope (NTT) on the nights starting on 2026 July 13 and 2026 September 04. ULTRACAM observes in three filters simultaneously and in both cases filters $u_s$, $g_s$ and $r_s$ were installed, which have similar bandpasses to traditional $ugr$ filters, but with higher throughput. We reduced the data using the HiPERCAM pipeline\footnote{https://github.com/HiPERCAM/hipercam} to carry out bias and flatfield correction, and performed point-spread function (PSF) photometry, given the relative crowdedness of the field. We used a Moffat function and five bright and well-isolated stars to determine the PSF. The data were subsequently calibrated with {\tt cam\_cal}\footnote{https://github.com/Alex-J-Brown/cam\_cal} using observations of the standard star GD50, which was observed on 2026 September 04, to determine zero-points for each filter. Extinction coefficients were determined for each night using the same stars employed in the PSF fit. 

Figure~\ref{fig:ultracam_full_lc} shows our ULTRACAM light curves of \name\ from both nights. Our light curves clearly recover the $P=9~{\rm min}$ photometric modulation in each band while also showing evidence for a multi-periodic component causing a periodically-changing amplitude. In Figure~\ref{fig:ultracam_lc} we show the light curve data from 2026 September 04 in each filter phase-folded and binned on the $9~{\rm min}$ period. 

\begin{figure}
    \centering
    \includegraphics[width=\linewidth]{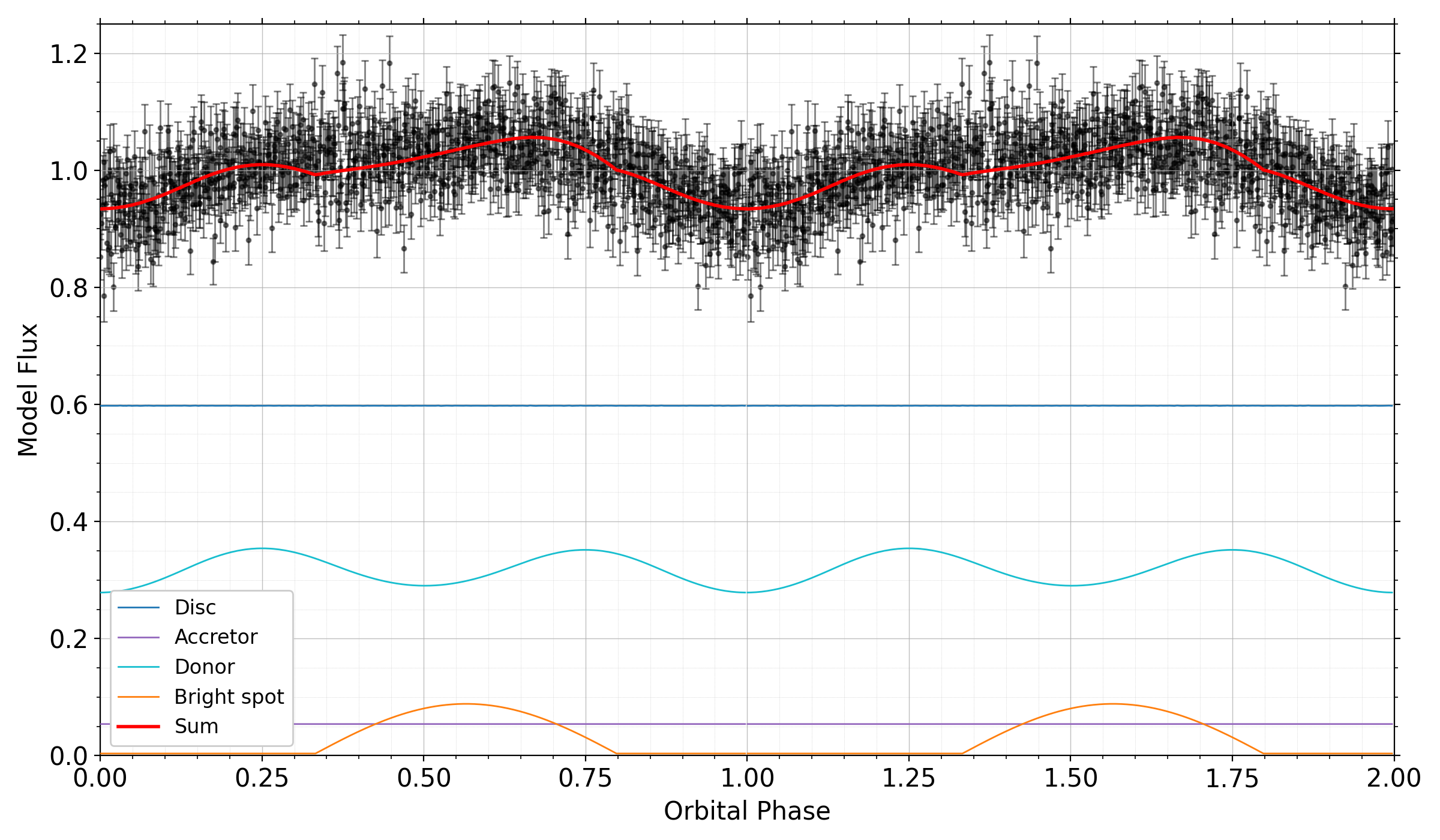}
    \caption{Preliminary light curve model (red) to the ULTRACAM $r_s$-band data for \name\ from 2026 September 04 (black). Individual flux components are separated and include the accretor (purple), the donor star (light-blue), the bright accretion disc (dark blue), and an accretion bright spot (orange).}
    \label{fig:lcurve_model_r}
\end{figure}
\begin{figure}
    \centering
    \includegraphics[width=\linewidth]{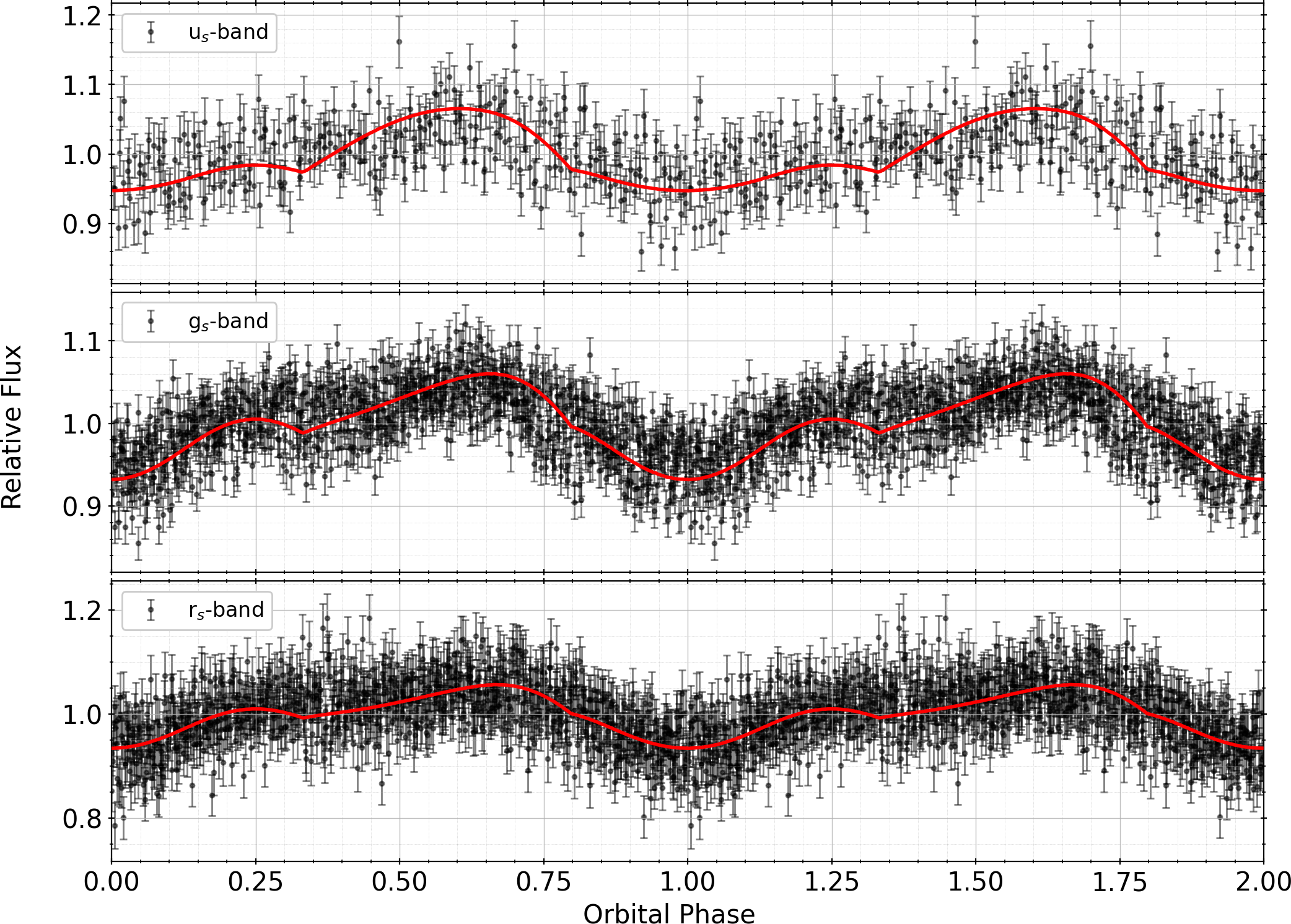}
    \caption{Preliminary light curve models (red) overplotted onto the ULTRACAM $u_s$-band (top), $g_s$-band (middle), and $r_s$-band (bottom) data for \name\ from 2026 September 04 (black).}
    \label{fig:lcurve_model_all}
\end{figure}

We performed preliminary light curve modelling with \texttt{lcurve} \citep{copperwheat2010} and demonstrate that the simultaneous 3-band ULTRACAM light curve of \name\ can be reproduced with three flux components: 1) a bright accretion disc, 2) a tidally deformed donor star, and 3) a bright flux source modulated at the orbital frequency visible for only part of the orbit. We attribute this third flux component to a bright spot located at the impact site of the accretion stream on the outer accretion disc. We present a light curve model decomposed into four total components in Figure \ref{fig:lcurve_model_r} and note that the accretion disc flux and accretor flux show no variability and are degenerate in their contributions to the preliminary modeling. Best-fitting preliminary models of \name\ are overplotted onto the data and presented in Figure \ref{fig:lcurve_model_all}. We leave a more detailed light curve analysis of \name\ to a future work.

\subsection{Archival ATLAS photometry}
The ATLAS project observes the night sky using five telescopes, two of which are located on the Hawaiian islands, and others are located at Sutherland (SA), Rio Hurtado (Chile), and Teide (Spain). We obtained forced image differencing photometry of the ATLAS images \citep{shingles2021}. There are a total of 1032 cyan band (420-650 nm) and 3209 orange band (560-820 nm) images available. We cleaned the data by removing low quality measurements (\texttt{chi}/\texttt{N} $>$ 3, \texttt{limmag} $<$ 17.5 mag, and where the flux error was twice the median error). This left 3670 epochs (907 $c$, 2763 $o$).

\begin{figure}
    \centering
    \includegraphics[]{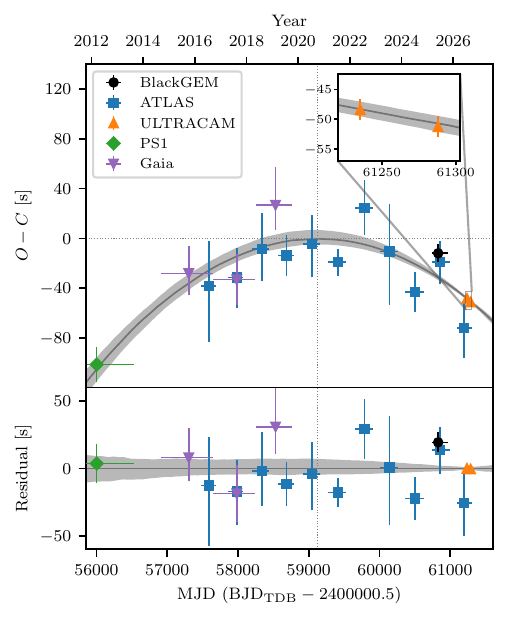}
    \caption{Observed minus calculated (O–C) times, measured against a linear ephemeris with P = 539.971838 s at the reference epoch BJD$_\mathrm{TDB}$ 2459127.5 (dotted vertical line). The grey band and line show the median and 16th–84th percentile range of the joint quadratic ephemeris. The bottom panel shows the residuals about the median curve. ATLAS seasons with uncertainties above 50 s are not shown.}
    \label{fig:OC}
\end{figure}

\begin{figure*}
    \centering
    \includegraphics[width=1.0\linewidth]{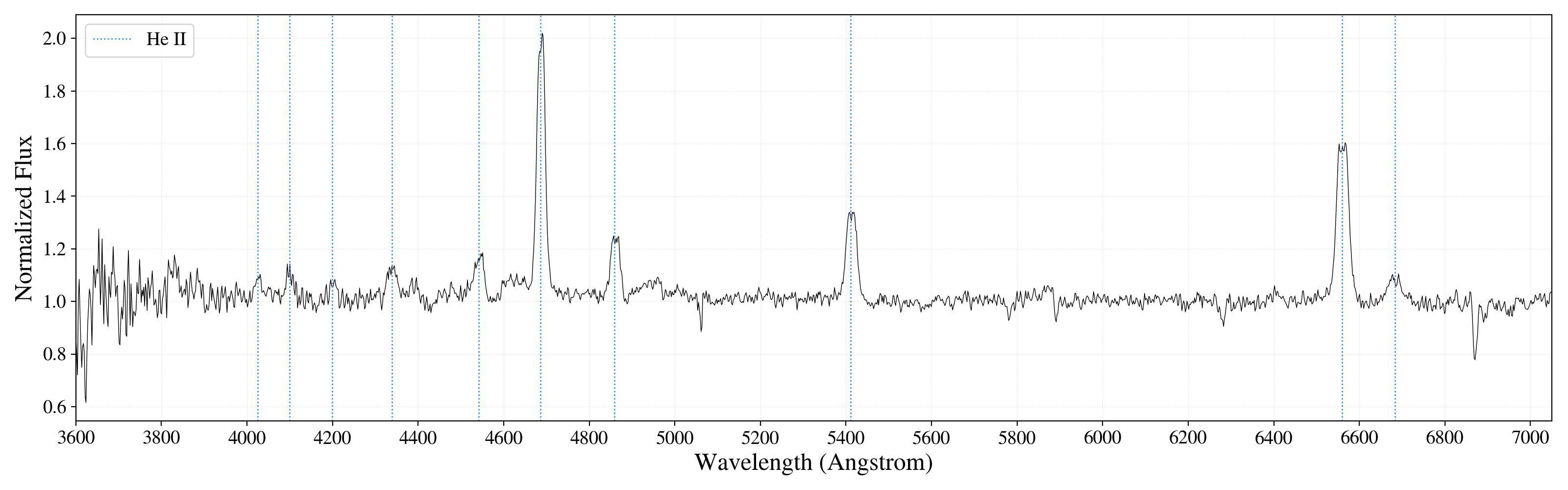}
    \caption{Average-combined continuum-normalized optical spectrum of \name\ at spectral resolution 6.3 \AA. He {\sc ii} emission features centered at $\lambda_0=$\heliumlines are marked as vertical blue lines.}
    \label{fig:combined_spectrum}
\end{figure*}
\begin{figure}
    \includegraphics[width=\linewidth]{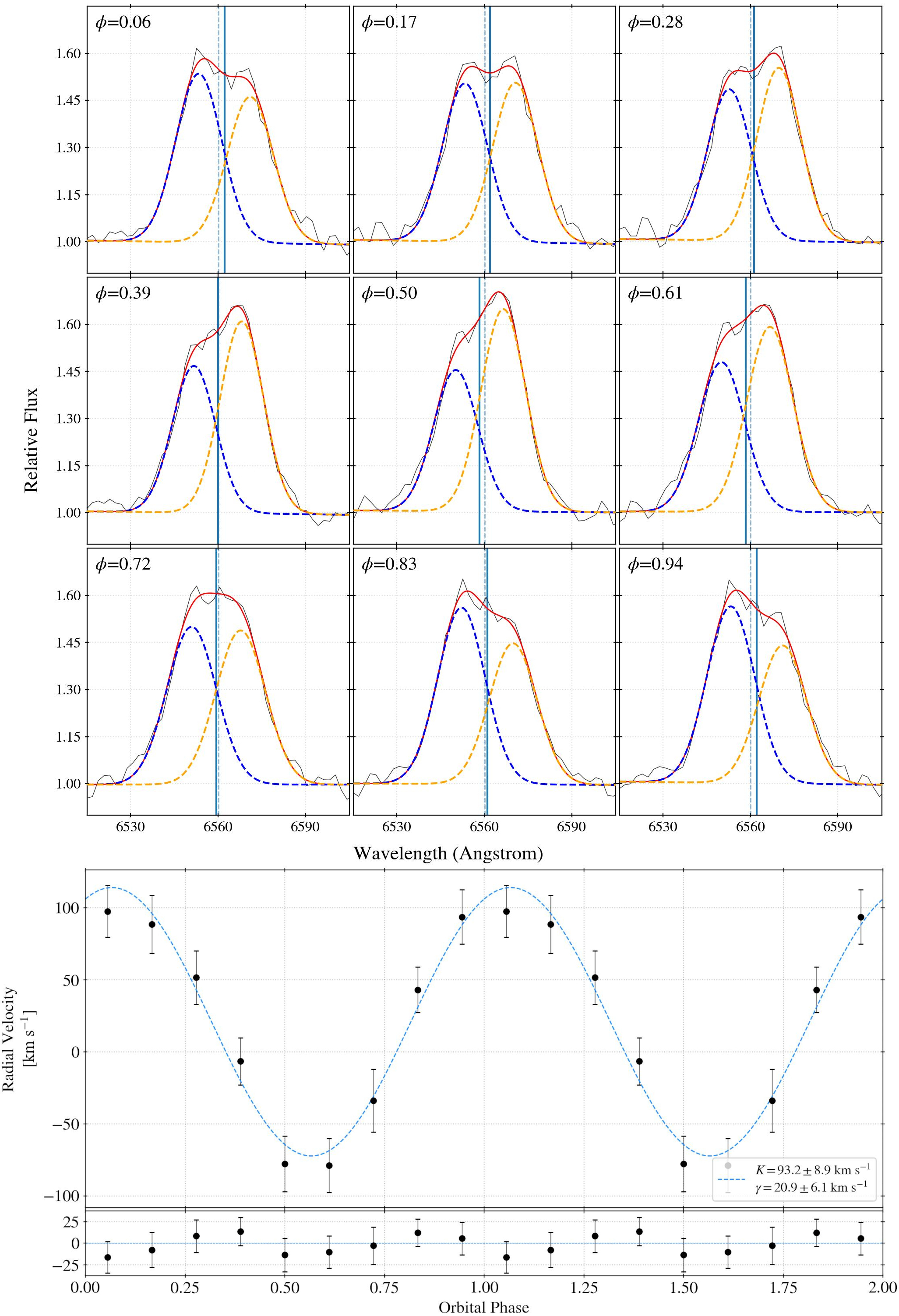}
    \caption{Top: Double-Gaussian fits (blue and orange dashed lines) to the He {\sc ii} 6560 emission feature for the 9 phase-mean-combined spectra of \name. The average of the mean wavelength values from the two Gaussian fits is marked with a vertical solid blue line.\newline
    Bottom: Best-fitting fixed-frequency exposure-integrated sine curve (blue line) to the radial velocities estimated from the He {\sc ii} 6560 emission feature (black error bars) for the 9 phase-mean-combined spectra of \name.}
    \label{fig:he6560_combined}
\end{figure}

With the quality cuts, the signal is already clearly visible in the data. However, to further improve the data quality, we experimented with various detrending methods. We fitted an offset per telescope, per observing season, per filter, which improved the signal recovery. We only obtained minor improvement by including linear terms in the local sky background, the PSF major and minor widths and the aperture-correction term, and a quadratic polynomial in detector position ($x$, $y$, $x^2$, $y^2$, $xy$). Each point was weighted by its inverse flux uncertainty, and a least-squares fit was iterated three times with 5$\sigma$ clipping based on the median absolute deviation of the weighted residuals. The residuals were divided by the target's mean flux in the matching Pan-STARRS1 bands, giving relative flux variations that were used in the period search and the timing analysis. We also tested a per-exposure zero-point term from nearby comparison stars, but this did not improve the fit, and we did not use it.

\subsection{Archival Pan-STARRS photometry}
The Pan-STARRS1 is an optical imaging survey telescope located on Haleakala (Hawaii, USA). In Pan-STARRS1 DR2 \citep{chambers2016}, there are 110 images available taken between 2009 and 2014. We downloaded the images and used forced photometry to measure the brightness of \name. The extraction of the photometry was needed because the target is located close to a relatively bright star. We only used images where the number of masked pixels is less than 25\%. We removed the $z$ and $y$ band data because the signal-to-noise was too low. After this procedure, we ended up with 42 usable epochs in the $gri$ bands with a signal-to-noise ratio of 37-44.

\subsection{\textit{Gaia} lightcurve}
\textit{Gaia} DR4 has an epoch photometry light curve available that contains 48 field-of-view transits between 2014 September and 2019 October. Each transit is about $40~{\rm s}$, and the cadence is irregular and is set by the \textit{Gaia} scanning law. Typical uncertainties are 1\% in the $G$ band. The uncertainties in the BP and RP bands is higher and we therefore did not use them. 

\subsection{Period Derivative}\label{sec:photometric_analysis}

We measured the orbital period and its derivative by jointly fitting all available photometry. We fitted the phase model: $\phi = \phi_0 + f_0(t-T_0) + 0.5 \dot{f}(t-T_0)^2$. To fit the light curve shape, we use a shared periodic waveform described by a Fourier series with three harmonics. We fitted this model to the data using \texttt{emcee} \citep{foreman-mackey2013}. 

To verify that this is a good model, we also fit each observing season of each dataset individually and visualized this in an observed - calculated (O-C) diagram, which we display in Figure \ref{fig:OC}. The fit that includes a period derivative results in a better fit than a linear ephemeris and is preferred by $6.9\sigma$ (see also the appendix for a more detailed discussion), and results in a period derivative $\dot{P}=(-1.57\pm0.16)\times10^{-12}~{\rm s~s^{-1}}$.

\section{Spectroscopic Observations}\label{sec:spectroscopy}

\subsection{Classification spectroscopy with NTT+EFOSC2}
We obtained one first-look optical spectrum of \name\ on 2026 May 23 using the 3.5-meter NTT telescope's ESO Faint Object Spectrograph camera 2 \citep[EFOSC2;][]{buzzoni1984} with grism Gr\#07 with a $1.0~{\rm arcsec}$ slit in 2$\times$2 binning mode, resulting in spectral resolution $7.3~{\rm\AA}$ over the wavelength range 3270--5240 \AA. We obtained one $600~{\rm s}$ exposure, which revealed only a broad emission feature at He {\sc ii} 4686~\AA. 

\subsection{Time series spectroscopy with SOAR+Goodman}
We obtained follow-up time-series optical spectroscopy of \name\ on 2026 September 06 using the Goodman High Throughput Spectrograph \citep{clemens2004} Red Camera at the 4.1-meter Southern Astrophysical Research (SOAR) Telescope. Our instrument configuration made use of the $400~{\rm l~mm^{-1}}$ grating with the $1.0~{\rm arcsec}$ slit in 2$\times$2 binning mode, resulting in dispersion $2.0~{\rm \AA~px^{-1}}$ and spectral resolution $6.3~{\rm \AA}$ over the wavelength range 3600--7050 \AA. The estimated seeing was between $0.8-1.1~{\rm arcsec}$ throughout our observations.

Our exposure sequence consisted of 7 consecutive 180-second exposures of \name\ with the slit aligned with parallactic angle, followed by at least 5 consecutive 0.5-second exposures of a HgArNe arclamp, used for accurate wavelength calibration. This continued for 4 hours of observations, including short overheads for readout and re-centering the object in the slit between each sequence. In total, we obtained 60 consecutive optical spectra of \name\ with this observing setup.

Our SOAR Goodman optical spectroscopy data was reduced using standard CCD data reduction techniques within \texttt{IRAF} \citep{tody1986}, including bias subtraction, flat field correction, and cosmic ray rejection. We estimated the dispersion solution by separately median-combining each of the nine groups of HgArNe lamp spectra in each sequence and manually identifying features with the \texttt{IRAF} task \texttt{identify}. We identified at least 25 emission features per combined lamp spectrum and fit a dispersion solution using a 4-term Legendre function with the \texttt{dispcor} task, resulting in residual RMS between 0.07--0.12 \AA\ for each combined lamp spectrum. We assigned the nine combined HgArNe lamp spectra to each of the 60 individual science exposures through interpolation, which assigned fractional lamp contributions from the two closest combined lamps to each science exposure based on the difference in mid-exposure times.

Figure \ref{fig:combined_spectrum} displays the average-combined continuum-normalized optical spectrum using the 60 individual SOAR observations of \name. Notably, the combined optical spectrum shows clear emission features for only He {\sc ii}, including $\lambda_0=$\heliumlines, which we mark with vertical dashed lines.


\section{Spectroscopic analysis}
\subsection{Individual spectrum radial velocities}\label{sec:single_rv}
For each of the 60 individual optical spectra of \name, we separately fit a double-Gaussian model to the broad emission features of He {\sc ii} 4686, He {\sc ii} 5412, He {\sc ii} 6560 \AA. The model included free parameters for the local continuum slope, a shared Gaussian width, $\sigma$, and unique Gaussian means ($\mu_1,\mu_2$) and amplitudes ($A_1,A_2$), representing the red-shifted and blue-shifted components of an accretion disc. We used the average of ($\mu_1,\mu_2$) to estimate the center of the emission features for radial velocity measurements.

We fit an exposure-integrated sine curve model to the 60 radial velocity measurements for each emission feature to estimate the velocity semi-amplitude and systemic velocity of each emission feature separately. These results are summarized in Table \ref{tab:singles_rv}. The spectroscopic period determined through the fit to the He {\sc ii} 4686 \AA\ and He {\sc ii} 5412 \AA\ emission features are in excellent agreement with the photometric period determined through long-baseline archival photometry. The best fitting spectroscopic period from the He {\sc ii} 6560 \AA\ feature is $>2\sigma$ offset from the photometric period.

\begin{table}
    \caption{Best-fitting exposure-integrated sine curve parameters to 60 individual-spectrum RV measurements for He {\sc ii} 4686, 5412, and 6560 \AA. The best-fitting values for an emission line centered on $\mathrm{H}\alpha$ is included for reference and demonstrates a significant systemic velocity offset from the He {\sc ii} features.}
    \label{tab:singles_rv}
    \begin{tabular*}{\columnwidth}{@{\extracolsep{\fill}} c c c c}
        \hline
        \hline
        Feature & Period & $K$ & $\gamma$ \\
        (\AA) & (s) & (${\rm km~s^{-1}}$) & (${\rm km~s^{-1}}$) \\[0.3em]
        \hline        
        He II 4686 & $\sym{540.0653177247965}{0.9946547974227947}{0}$ & $\sym{148.6236}{14.0535}{0}$ & $\sym{77.4360}{8.5175}{0}$ \\
        He II 5412 & $\sym{540.1168112171331}{1.7685185718720657}{0}$ & $\sym{145.1171}{21.7955}{0}$ & $\sym{57.9205}{13.1653}{0}$ \\
        He II 6560 & $\sym{543.9924128860877}{1.5970003645719628}{0}$ & $\sym{123.2876}{16.7732}{0}$ & $\sym{14.3044}{9.6773}{0}$ \\
        \hline
        $\mathrm{H}\alpha$~(6563) & $\sym{544.1517962335108}{1.608418911626711}{0}$ & $\sym{121.6439}{16.7876}{0}$ & $\sym{-106.0425}{9.7084}{0}$ \\
        \hline
        \hline
    \end{tabular*}
\end{table}

\begin{table}
    \renewcommand{\arraystretch}{1.5}
    \centering
    \caption{Archival, measured, and derived parameters for \name.}
    \label{tab:main_table}

    \begin{tabular*}{\columnwidth}{@{\extracolsep{\fill}} l r l}
        \hline\hline\\[-0.4cm]
        
        \multicolumn{3}{c}{Archival Parameters} \\
        \hline
            source\_id & $\sourceid$ & Gaia DR4\\
            ${\rm RA}$ & \ra & 2017.5\\
            ${\rm Dec}$ & \dec & 2017.5\\
            Parallax & $\parallax$ & $\mas$ \\
            Tentative parallax bias & $\tentativeparallaxbias$ & $\mas$ \\
            Distance & 3.69$^{+1.06}_{-0.91}$ & kpc \\
            PM$_{\rm RA}$ ($\mu_\alpha$) & $\pmra$ & $\mas~yr^{-1}$\\
            PM$_{\rm Dec}$ ($\mu_\delta$) & $\pmdec$ & $\mas~yr^{-1}$\\
            ${\rm Gaia~G}$ & $\gaiaG$ & {mag}\\
            ${\rm Gaia~G_{BP}}$ & $\gaiaBP$ & {mag}\\
            ${\rm Gaia~G_{RP}}$ & $\gaiaRP$ & {mag} \\
            $E{\rm (G_{BP}-G_{RP})}$ & $\ebprp$ & {mag}\\[0.3 em]

        \multicolumn{3}{c}{Photometric Ephemeris }\\
        \hline
            Period $P$ & $539.971838 \pm 0.000010$ & s\\
            Period derivative $\dot{P}$ & $(-1.57 \pm 0.16)\times10^{-12}$ & s s$^{-1}$ \\
            Reference epoch  & $2459127.50311 \pm 0.00007$ & BJD$_\mathrm{TDB}$ \\[0.3 em]

        \multicolumn{3}{c}{Optical Spectroscopy}\\
        \hline
            Semi-amplitude & $\velocitysemiamp$ & $\kms$ \\
            Systemic Velocity & $\systemicvelocity$ & $\kms$ \\            
        \hline
        \hline
    \end{tabular*}
\end{table}

\subsection{Combined spectrum radial velocities}

We fixed the orbital period to the value from our best-fitting ephemeris described in Section \ref{sec:photometric_analysis} and split our 60 SOAR+Goodman spectra into 9 evenly-sized phase bins using the error-weighted mean flux values, accounting for fractional bin overlap from finite exposure times, allowing each spectrum to contribute to multiple bins based on its orbital phase coverage.

For each of the 9 phase-combined spectra, we estimated the radial velocities of the He {\sc ii} 4686, 4859, 5412, and 6560 \AA\ features separately by fitting a double-Gaussian model and determined spectroscopic orbital solutions by fitting an exposure-integrated sine function to the 9 radial velocity measurements, following the methods described in Section \ref{sec:single_rv}. 

The best-fitting double-Gaussian models are over-plotted onto the He {\sc ii} 6560 \AA\ data for the 9 phase-combined spectra in Figure \ref{fig:he6560_combined} (top). The amplitudes of the two Gaussian model components shift systematically with time, potentially tracing an accretion bright spot throughout the binary orbit.

We present the best fitting exposure-integrated sine model over-plotted on the radial velocity measurements for the He {\sc ii} 6560 \AA\ feature in Figure \ref{fig:he6560_combined} (bottom). We calculated the weighted mean value of the velocity semi-amplitude and systemic velocity for each of the four fitted emission features to determine the representative values for \name\ at $K=\velocitysemiamp~{\rm km~s^{-1}}$ and $\gamma=\systemicvelocity~{\rm km~s^{-1}}$, which we report in Table \ref{tab:main_table}.
\begin{figure*}
    \centering
    \includegraphics[width=0.7\textwidth]{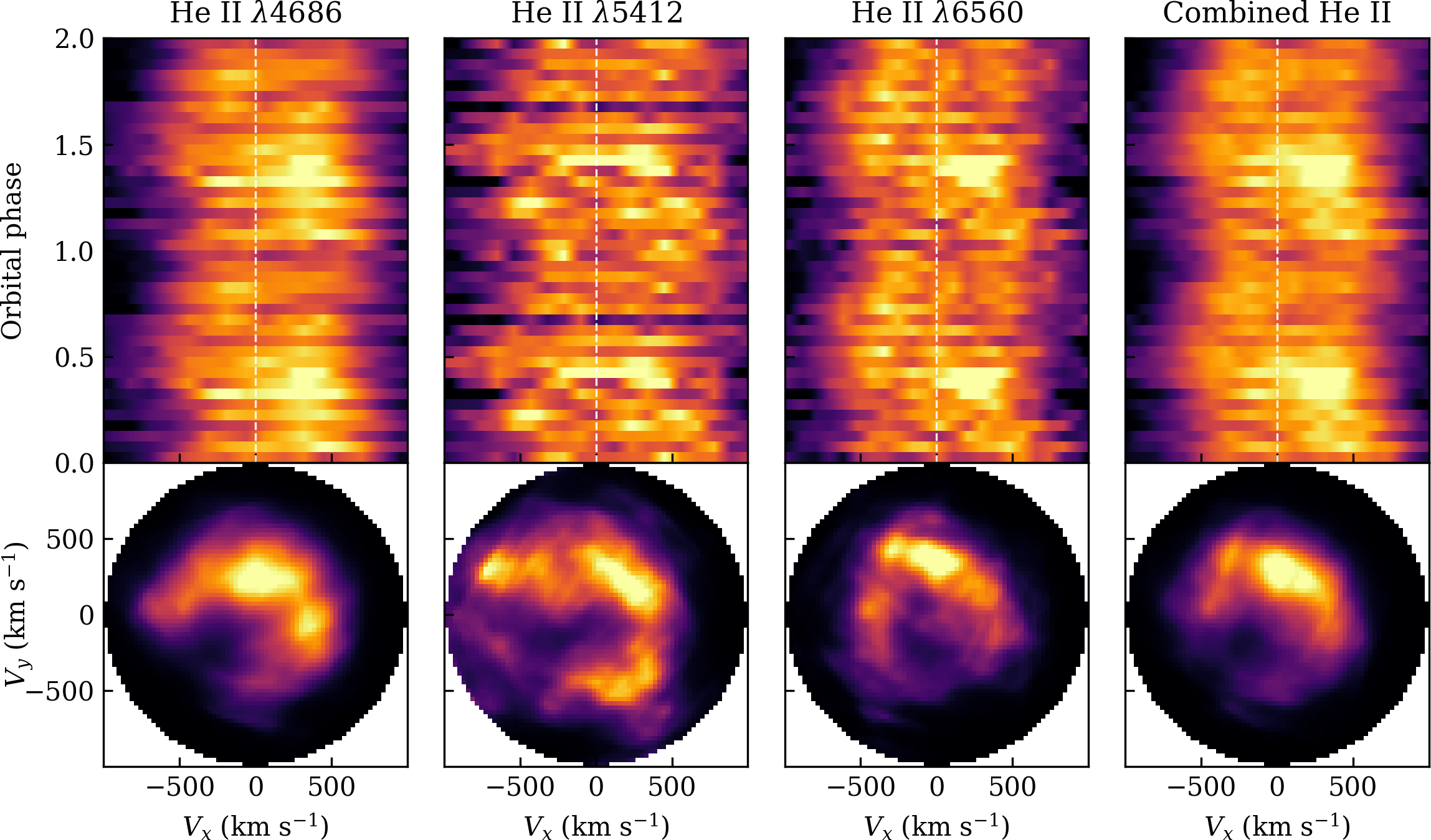}
    \caption{Trailed emission-line spectra (upper panels) and maximum-entropy Doppler maps (lower panels) made from 60 SOAR+Goodman spectra. The four pairs show He\,II 4686, He\,II 5412, He\,II 6560, and their co-added profile. The trails are shown over two orbital cycles with 20 phase bins per cycle; each Doppler map was reconstructed from the 60 individual spectra.}
    \label{fig:doppler_tomography}
\end{figure*}

\subsection{Doppler tomography}
A trailed spectrum shows how an emission-line profile changes with orbital phase; Doppler tomography inverts these phase-resolved profiles to map line emission in velocity space, giving an indirect view of the accretion flow \citep{Marsh1988}. We used the 60 SOAR+Goodman spectra described above, each with a 180-s exposure time, and folded them on $P_{\rm orb}=539.97~{\rm s}$. We selected the prominent He {\sc ii} lines at 4685, 5412, and 6560~\AA\ (Figure~\ref{fig:combined_spectrum}), normalized with a local linear continuum to each exposure, and formed individual velocity-space trails and an equal-weight co-added trail. We reconstructed Doppler maps from the unbinned trails with \texttt{PyDoppler}, a Python wrapper for Spruit's maximum-entropy mapping code
\citep{Spruit1998,Santisteban2021}; the trails and maps are shown in Figure~\ref{fig:doppler_tomography}. The Doppler maps show extended, disc-like emission and a localized high-luminosity region that may be associated with the bright spot, where the transferred material impacts the outer edge of the accretion disc. This interpretation is tentative because the zero-point of the orbital phase is arbitrary. Each 180-s integration spans $\simeq0.3$ orbit, so phase smearing limits the detail recoverable from the trails and tomograms; shorter exposures would improve the maps.


\section{Discussion}

\subsection{Comparison to other ultracompact binaries}

In Table \ref{table:known_systems} we show the AM CVn systems with orbital periods shorter than 14 min and indicate whether they are disc accreting systems in a high state or accrete via direct impact. The two most compact systems, HM~Cnc and eRASSU~J0608, are direct impact accretors, with the next four systems (including \name) being high state disc accreting systems, where ZTF\,J0546+3843 and ZTF\,J1858--2024  show a mixture of He {\sc i} and He {\sc ii} in their spectra but ATLAS\,J1013+4516 appears to show only He {\sc ii} emission, similar to \name. The mixed appearance of He {\sc i} and He {\sc ii} is a strong indicator of a varying mass-accretion rate at these short periods, likely reflecting varying levels of entropy in the donor star. Then we reach V407~Vul, a direct impact system, and then ES Cet, which is, like \name, a disc system. Curiously, the only other direct impact system, 3XMM~J0510, has a much longer orbital period of 23.6 min.

\begin{figure}
    \centering
    \includegraphics[width=\columnwidth]{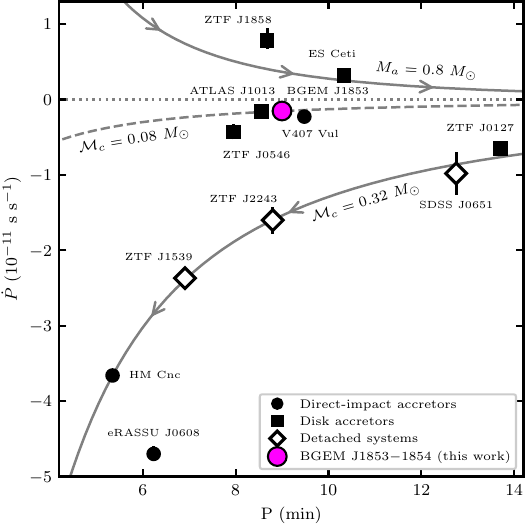}
    \caption{The orbital period versus the orbital period derivative of white dwarf binary systems. The lower solid and dashed curves show orbital decay driven purely by gravitational-wave emission, with $\mathcal{M}_c$ the chirp mass. The upper curve shows the outspiraling branch of stable He mass transfer from \citet[][eq.~10]{kaplan2012}, for an accretor mass $M_a = 0.8\,M_\odot$. Adapted from \citet{chakraborty2024}. }
    \label{fig:P_Pdot}
\end{figure}

\begin{figure*}
    \centering
    \includegraphics[width=0.9\textwidth]{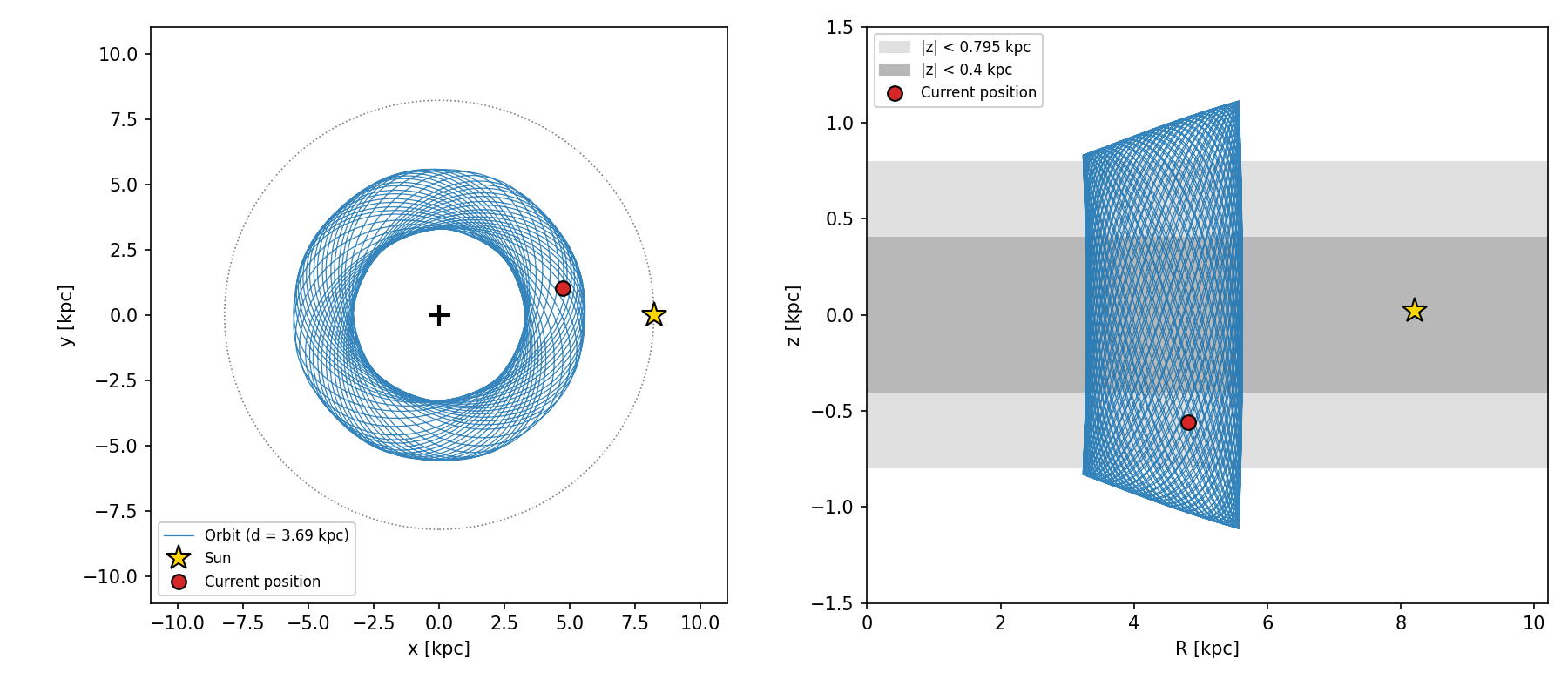}
       \caption{Orbit of \name\ over 5 Gyr for a distance of 3.69 kpc. Left panel: Face-on Galactic view. Right panel: Edge on Galactic view. The grey bands mark the scale heights for the thin and thick disc. The red dot shows the current position of the object, and the star the position of the sun.}
    \label{fig:kinematics}
\end{figure*}

\begin{figure}
    \centering
    \includegraphics[width=\columnwidth]{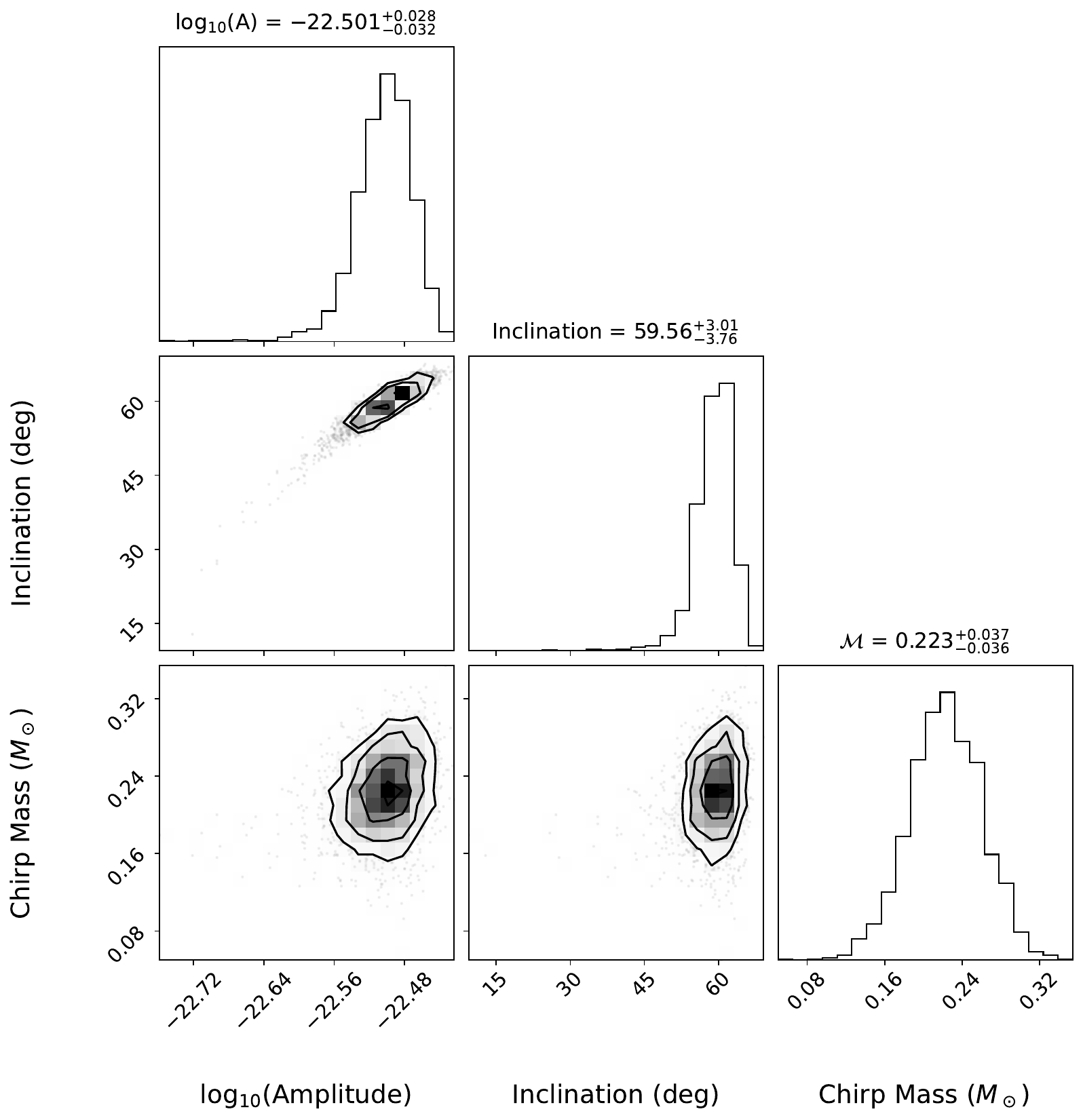}
       \caption{Posterior distribution for the GW amplitude (log$_{10}$(A)), inclination angle ($\iota$) and chirp mass ($\mathcal{M}$) for \name\, after four years of gravitational wave observations.}
    \label{fig:corner_plot}
\end{figure}

\citet{Galiullin2026} determined that high-state systems, make up only $\sim$5\% of AM CVn systems \citep[see also][]{Rodriguez2025}. With the expanding discovery of more high state systems, especially at the very shortest period, this will be important for confronting population synthesis models, which predict the number of AM~CVn binaries as a function of orbital period, and for models of direct impact accretors whose number depends on their lifetime as direct accretors.

The fact that \name\ is a high state system with an accretion disc means we can make an estimate on the minimum mass for the accretor and the mass donor star. We use models shown in figure 5 of \citet{chakraborty2024} which sets the minimum mass of both stars assuming the donor fills its Roche lobe and the accretor can be described using the zero temperature mass of Eggleton quoted in \citet{VerbuntRappaport1988}. For a disc accreting system with a period of 9.0 minutes, we find a minimum mass for the accretor of 0.49 {$M_{\odot}$} and the donor of 0.072 {$M_{\odot}$}. 

\subsection{The orbital period change}\label{sec:pdot}
Figure~\ref{fig:P_Pdot} shows that the measured period derivative is small: if driven by gravitational-wave emission alone, it would imply a chirp mass of only $\approx0.08\,M_\odot$, inconsistent with our mass estimates for both components. In a mass-transferring system, however, the angular momentum lost to gravitational waves drives mass transfer from the donor to the more massive accretor, which by itself widens the orbit. The net period change depends on how the donor responds to mass loss, parametrized by $\zeta = d\ln R_2/d\ln M_2$ \citep[e.g.][]{Green2026}. 

For typical AM~CVn masses ($M_1 = 0.8\,M_\odot$, $M_2 = 0.1\,M_\odot$), $\dot P_{\rm GW} = -8.5\times10^{-12}$\,s\,s$^{-1}$ and the measured $\dot P$ requires $\zeta \approx 0.7$. A fully degenerate donor has $\zeta = -1/3$ and would lead to an increasing period. Instead, $\zeta \gtrsim 0.7$ points to a semi-degenerate donor or a still-contracting He-star donor, placing the system before or near the period minimum, as expected for the He-star channel. 

\subsection{\textit{LISA} detectability}
To predict the expected gravitational wave signal of \name, we employed the parallel-tempered Markov Chain Monte Carlo algorithm, \textsc{ucb\_mcmc} within the \textsc{ldasoft}\footnote{\url{https://github.com/nsgs-analysis-center/glass}} package \citep{glass}, where we have assumed $M_{1}=0.8~{\rm M_\odot}$, $M_{2}=0.1~{\rm M_\odot}$ and a distance of 3.69$^{+1.06}_{-0.91}~{\rm kpc}$. We estimate the distance and the Galactic kinematic for \name, following the same approach as described in Sec. 3.3. in \citet{KupferLISA24}, from its \textit{Gaia} DR4 parallax corrected with the Parallax bias correction and proper motions using a Bayesian approach with an exponentially decreasing volume density prior. Its Galactic kinematics place it in the thick disc, so we adopt $L=795$\,pc (Fig.\,\ref{fig:kinematics}). Since the fractional uncertainty of the parallax is roughly 55\,\%, the resulting distance depends strongly on the assumed prior. The sky position and orbital period were fixed and the inclination was set to $\iota=60^\circ$, while a prior was applied to the distance. The simulation uses an estimated astrophysical foreground from the unresolved Galactic binaries as described in \citet{cornish2017}.

We ran the simulation for 3, 6, 12, and 48 months. Following the definition in Sec. 4 in \citet{KupferLISA24}, which states that a source is detected in \textit{LISA} when the posterior distribution shows a closed contour, the source will be detected already after 3 months of \textit{LISA} observations with an ${\rm SNR}\approx8$, adding \name\ to the growing number of verification binaries for \textit{LISA}. After 48 months of \textit{LISA} observations, we predict \name\ is detected with an ${\rm SNR}\approx30$ with an uncertainty for the inclination of $\Delta\iota\approx4^\circ$ and a precision for the gravitational wave amplitude ($\mathcal{A}$) of $\sigma_\mathcal{A}/\mathcal{A}\le0.5\%$. The chirp mass is expected to be measured with $\mathcal{M} = 0.22\pm0.04~{\rm M_\odot}$ (Fig.\,\ref{fig:corner_plot}). The chirp mass uncertainty is driven by the large uncertainty on the distance due to poor parallax measurement.  

\begin{table*}
    \caption{AM CVn systems with orbital periods shorter than 14 min. The last column indicates whether the system under goes direct accretion or is always in a high state (information taken from \citet{Green2025}, and \citet{chickles2026} for ATLAS J1013+4516.)} \label{table:known_systems}
    \begin{center}
        \begin{tabular}{lrrr}
            \hline
            Name & Other Name & Orbital Period  (min) & Accretion state \\
            \hline
            HM Cnc & RX J0806.3+1527 & 5.35 & Direct \\
            eRASSU J0608--7040 &  & 6.24 & Direct \\
            ZTF J0546+3843    &  & 7.95 & High State \\
            ATLAS J1013+4516 & & 8.56 & High State \\
            ZTF J1858--2024    &  & 8.68 & High State \\
            \name & & 9.00 & High State \\
            V407 Vul & RX J1914.4+2456 & 9.48 & Direct \\
            ES Cet & KUV 01584--0939 & 10.3 & High State \\ 
            ZTF J0425+3858 & &  13.2 & High State \\
            \hline  
            \hline
        \end{tabular}
    \end{center}
\end{table*}

\section{Conclusion}

\name\ was found in the BlackGEM Fast Synoptic Survey to be a 9-minute orbital period ultra-compact accreting binary of the AM CVn class. In its spectra, it shows double-peaked He {\sc ii} emission features on a hot, blue continuum. No Hydrogen Balmer or He {\sc i} emission is detected. Recovery of the orbital photometric period in archival data allows a measurement of a period derivative at the level of $\dot{P} = (1.57 \pm 0.16) \times 10^{-12}~{\rm s~s^{-1}}$, lower than expected if the mass-losing donor star was fully degenerate, indicating a likely offset of the gravitational wave emission-induced orbital in-spiral with the mass-transfer-induced orbital widening. \name\ is part of a growing population of ultra-compact accreting binary white dwarf systems that are expected to be strong gravitational wave emitters in the \textit{LISA} frequency band, as well as test systems for understanding the physics of mass-transfer between (semi-)degenerate stellar remnants, linking them to the population of thermonuclear supernovae.

\begin{acknowledgments}

Based on observations with the BlackGEM telescope array. The BlackGEM telescope array is built and run by a consortium consisting of Radboud University, the Netherlands Research School for Astronomy (NOVA), and KU Leuven with additional support from Armagh Observatory and Planetarium, Durham University, Hamburg Observatory, Hebrew University, Las Cumbres Observatory, Tel Aviv University, Texas Tech University, Technical University of Denmark, University of California Davis, the University of Barcelona, the University of Manchester, University of Potsdam, the University of Valparaiso, the University of Warwick, and Weizmann Institute of science. BlackGEM is hosted and supported by ESO at La Silla.

Based on observations obtained at the Southern Astrophysical Research (SOAR) telescope, which is a joint project of the Ministério da Ciência, Tecnologia e Inovações do Brasil (MCTI/LNA), the US National Science Foundation’s NOIRLab, the University of North Carolina at Chapel Hill (UNC), and Michigan State University (MSU).

ULTRACAM operations are funded by the Science and Technology Facilities Council (grant ST/Z000033/1). IP acknowledges support from the Royal Society through a University Research Fellowship (URF\textbackslash R1\textbackslash 231496). VSD is supported by a Leverhulme Research Fellowship (RF-2025-297/9) and the Spanish Ministry of Science, Innovation and Universities (PID2023-151588NB-I00).

This work has made use of data from the Asteroid Terrestrial-impact Last Alert System (ATLAS) project. The Asteroid Terrestrial-impact Last Alert System (ATLAS) project is primarily funded to search for near earth asteroids through NASA grants NN12AR55G, 80NSSC18K0284, and 80NSSC18K1575; byproducts of the NEO search include images and catalogs from the survey area. This work was partially funded by Kepler/K2 grant J1944/80NSSC19K0112 and HST GO-15889, and STFC grants ST/T000198/1 and ST/S006109/1. The ATLAS science products have been made possible through the contributions of the University of Hawaii Institute for Astronomy, the Queen’s University Belfast, the Space Telescope Science Institute, the South African Astronomical Observatory, and The Millennium Institute of Astrophysics (MAS), Chile.

The Pan-STARRS1 Surveys (PS1) and the PS1 public science archive have been made possible through contributions by the Institute for Astronomy, the University of Hawaii, the Pan-STARRS Project Office, the Max-Planck Society and its participating institutes, the Max Planck Institute for Astronomy, Heidelberg and the Max Planck Institute for Extraterrestrial Physics, Garching, The Johns Hopkins University, Durham University, the University of Edinburgh, the Queen's University Belfast, the Harvard-Smithsonian Center for Astrophysics, the Las Cumbres Observatory Global Telescope Network Incorporated, the National Central University of Taiwan, the Space Telescope Science Institute, the National Aeronautics and Space Administration under Grant No. NNX08AR22G issued through the Planetary Science Division of the NASA Science Mission Directorate, the National Science Foundation Grant No. AST-1238877, the University of Maryland, Eotvos Lorand University (ELTE), the Los Alamos National Laboratory, and the Gordon and Betty Moore Foundation.

This research was supported by Deutsche Forschungsgemeinschaft (DFG, German Research Foundation) under Germany’s Excellence Strategy - EXC 2121 "Quantum Universe" – 390833306. Co-funded by the European Union (ERC, CompactBINARIES, 101078773). Views and opinions expressed are however those of the author(s) only and do not necessarily reflect those of the European Union or the European Research Council. Neither the European Union nor the granting authority can be held responsible for them. PJG is partly supported by NRF SARChI grant 111692.

This work made use of Astropy:\footnote{http://www.astropy.org} a community-developed core Python package and an ecosystem of tools and resources for astronomy \citep{astropy2013, astropy2018, astropy2022}. 
\end{acknowledgments}

\facilities{
    SOAR (Goodman),
    NTT (EFOSC2, ULTRACAM),
}

\software{
    astropy\citep{astropy2013, astropy2018, astropy2022},  
}

\bibliography{00_main.bib}
\bibliographystyle{aasjournalv7}

\appendix

\section{A quadratic versus linear ephemeris }

\begin{figure*}
    \centering
    \includegraphics[]{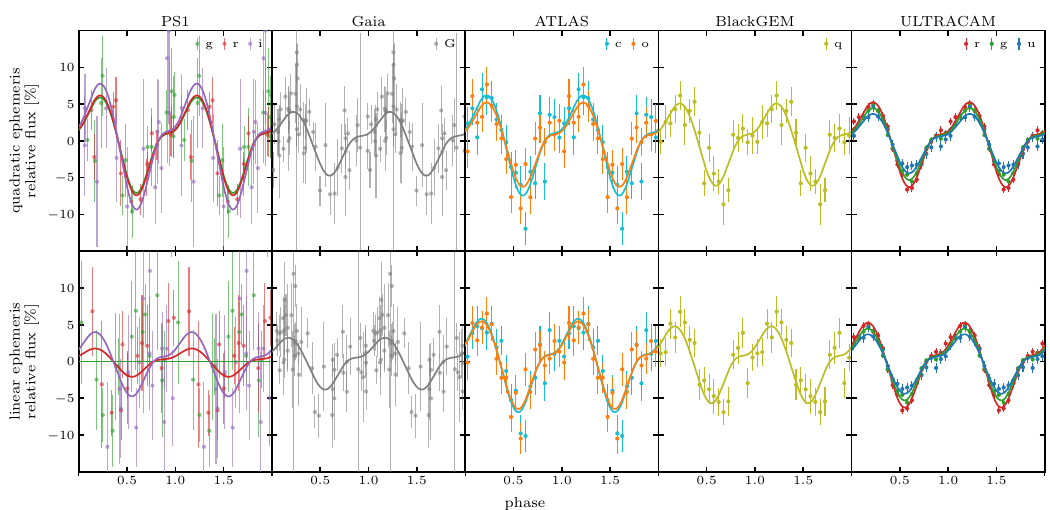}
    \caption{The lightcurve folded on the best-fitting quadratic ephemeris ($P = 539.971838 \pm 0.000010$ s at BJD$_\mathrm{TDB}$ 2459127.5, $\dot P = (-1.57 \pm 0.16)\times10^{-12}$; top) and on the best-fitting linear ephemeris ($P = 539.971765$ s, $\dot P = 0$; bottom). }
    \label{fig:pdot_vs_linear}
\end{figure*}

Figure \ref{fig:pdot_vs_linear} shows each dataset folded on the best-fitting quadratic ephemeris and on the best-fitting linear ephemeris. For both fits, the light-curve shape, gains, offsets and error scales are refitted. Near the reference epoch (ATLAS, BlackGEM, ULTRACAM) the two folds are nearly identical, but the early PS1 (2010–2014) and Gaia (2014–2019) data drift out of phase under the linear ephemeris. The linear model compensates by lowering the fitted PS1 and Gaia amplitudes and raising their error scales, which washes out the PS1 modulation. Allowing for $\dot P$ improves the fit by $\Delta\chi^2 = -2\Delta\ln\mathcal{L} = 48.1$ for one additional parameter, mostly from PS1 (28.1), BlackGEM (9.2) and Gaia (6.7), with ATLAS and ULTRACAM adding only 4.2. This corresponds to a false-alarm probability of $4\times10^{-12}$, i.e. a $6.9\sigma$ detection of a negative $\dot P$, consistent with the posterior, which places $\dot P$ $9.5\sigma$ from zero.

\end{document}